\documentclass[copyright,creativecommons]{eptcs}
\providecommand{\event}{EXPRESS/SOS 2026}

\usepackage{iftex}
\ifpdf
  \usepackage{underscore}
  \usepackage[T1]{fontenc}
\else
  \usepackage{breakurl}
\fi
\usepackage{amsmath,amssymb,mathtools,amsthm}
\usepackage{mathrsfs}
\usepackage{stmaryrd}
\usepackage{listings}
\usepackage{xcolor}
\usepackage{enumitem}
\usepackage{tikz}
\usepackage{cite}
\usetikzlibrary{arrows.meta,positioning}
\hypersetup{colorlinks=true,linkcolor=blue!70!black,citecolor=blue!70!black,urlcolor=blue!70!black}

\setlist[enumerate,1]{label=\textup{(\arabic*)}}

\theoremstyle{definition}
\newtheorem{definition}{Definition}[section]

\theoremstyle{plain}
\newtheorem{lemma}[definition]{Lemma}

\newtheorem{theorem}[definition]{Theorem}

\lstdefinelanguage{ZipperGen}{
  keywords={workflow,act,msg,if,then,else,while,do,exit,return,var,
            parallel,branch,true,false,and,or,not},
  keywordstyle=\bfseries\color{blue!70!black},
  identifierstyle=\color{black},
  commentstyle=\itshape\color{gray},
  stringstyle=\color{red!70!black},
  morecomment=[l]{//},
  morestring=[b]",
  sensitive=true,
}
\AtBeginDocument{}

\newcommand{\sem}[1]{\llbracket #1 \rrbracket}
\newcommand{\Enr}{\mathsf{Enr}}
\newcommand{\df}{\mathrel{\mathop:}=}
\newcommand{\proj}[2]{\pi_{#1}(#2)}
\newcommand{\projch}[3]{\pi_{#1}^{#3}(#2)}
\newcommand{\LS}[1]{\mathscr{L}(#1)}       
\newcommand{\ActF}[3]{\mathtt{act}\ #1 : #2 = #3}
\newcommand{\IfT}[2]{\mathsf{if}_{\top}(#1@#2)}
\newcommand{\IfF}[2]{\mathsf{if}_{\bot}(#1@#2)}
\newcommand{\WhT}[2]{\mathsf{while}_{\top}(#1@#2)}
\newcommand{\WhF}[2]{\mathsf{while}_{\bot}(#1@#2)}

\newcommand{\kpar}{\ensuremath{\mathsf{parallel}}}
\newcommand{\parloc}{\ensuremath{\mathsf{parloc}}}
\newcommand{\Rec}[1]{\ensuremath{\mathcal{R}(#1)}}    
\newcommand{\cmain}{\ensuremath{\mathsf{main}}}   
\newcommand{\CName}{\ensuremath{\mathsf{CName}}}  
\newcommand{\ch}{c}                               
\newcommand{\Chc}[2]{\ensuremath{\mathsf{Ch}^{#1}(#2)}} 
\newcommand{\CtrlTag}[1]{\ensuremath{\mathsf{tag}_{\mathsf{ctrl}}^{#1}}}
\newcommand{\llangle}{{\langle\hspace{-0.2em}\langle}}
\newcommand{\rrangle}{{\rangle\hspace{-0.2em}\rangle}}
\newcommand{\ltr}[2]{\llangle #2 \rrangle}             
\newcommand{\lpref}[2]{\ltr{#1}{#2}_{\mathsf{pref}}}   
\newcommand{\sempref}[1]{\llbracket #1 \rrbracket_{\mathsf{pref}}}
\newcommand{\ZipPost}{\ensuremath{\mathsf{ZipPost}}}
\newcommand{\ZG}{\textnormal{\textsc{ZipperGen}}}
\newcommand{\forget}{\mathsf{forget}}
\newcommand{\sndcnt}[3]{\#\mathsf{snd}_{#1\to #2[#3]}}
\newcommand{\rcvcnt}[3]{\#\mathsf{rcv}_{#1\to #2[#3]}}

\begin{document}

\title{Deadlock-Free Parallel Regions for Projected Workflows}
\def\titlerunning{Deadlock-Free Parallel Regions for Projected Workflows}

\author{Benedikt Bollig
\institute{Université Paris-Saclay, CNRS, ENS Paris-Saclay, LMF\\
Gif-sur-Yvette, France}
}
\def\authorrunning{B. Bollig}
\def\copyrightholders{Benedikt Bollig}

\maketitle

\begin{abstract}
Projected workflow languages describe a distributed protocol once and compile it to
one local program per participant.  Many agent workflows are not purely
sequential: independent streams of tasks may proceed at the same time
while sharing some participants, such as a user or a calendar
service.  The \ZG{} workflow language gives deadlock-freedom guarantees
for sequential coordination, in particular for LLM-agent workflows, but
its core language has no parallel construct.
We add such a construct: a structured parallel-region operator whose
branches are full workflows and may share lifelines.  Projection assigns
separate branch-local channel names to messages in different branches,
although no channel annotations are written in the source program.  A
shared lifeline is projected to one local program with a local
interleaving operator over the corresponding branch projections.
We define the semantics using message sequence charts (MSCs), which record
local event orders and message matching.  A parallel region admits those
interleavings of branch executions in which all messages are matched in
FIFO order and the induced causal relation is acyclic.  This check
includes the broadcasts generated by projection to communicate control
decisions.  The broadcasts are erased only from the final observation,
which retains channel names.  For this combination of shared lifelines,
asynchronous FIFO communication, generated control messages, and
branch-local channels, we prove exact MSC correspondence and
deadlock-freedom of the projected programs.
\end{abstract}

\section{Introduction}
\label{sec:intro}

In a projected workflow language, a distributed protocol is described by a
global program, from which projection derives a local program for each
participant.  \ZG{} is such a language for multi-agent
coordination~\cite{BolligFN2026}, with messages, local actions such as tool
calls, conditionals, loops, and sequential composition.  Its semantics is
based on message sequence charts (MSCs)~\cite{itu-msc}, where each
participant is represented by a \emph{lifeline} on which events are linearly
ordered, and messages connect send events with their matching receives.
This provides a formal basis for visualization, model checking, and runtime
verification.

Sequential composition imposes an order on the actions of every participant
shared by the composed workflows.  However, this order need not be part of
the intended protocol.  Consider two email workflows, one for a user's work
mailbox and one for their personal mailbox.  Both use the same writing
agent to draft replies and ask the user to approve them.  Composing these
workflows sequentially would fix the order of their actions at the writing
agent and the user, although either email could be handled first.
To express this independence, we need a parallel construct that allows
workflows to share participants.

In this paper, we extend \ZG{} with parallel regions whose components,
called \emph{branches}, are full workflows and may share lifelines.
In particular, a branch can itself contain conditionals, loops, or further
parallel regions.  Projection generates branch-local FIFO channels for all
branches, so the programmer can compose workflows without annotating their
messages to distinguish the branches.  At a shared lifeline, it also
combines the local branch programs using an interleaving operator.

Interleaving the local programs independently can produce orders that do
not describe a distributed execution.  For example, consider two branches
consisting of messages $A\to B$ and $B\to A$, respectively.  If both
participants place their receive before their send, the local orders and
message edges together form a causal cycle: each send would have to wait
for the other.  We therefore interpret a parallel region by those
interleavings of its branch executions in which all messages are matched
in FIFO order and the induced causal relation is acyclic.

This interpretation also accounts for the control messages generated by
projection.  To implement a conditional or loop, the participant evaluating
its guard broadcasts the decision to the other participants concerned.
These broadcasts contribute to message matching and causal order, and
therefore remain present when parallel executions are formed and checked.
They are erased only from the final observation, which retains the
generated channel names.

We prove that the projected programs generate exactly the MSCs defined by
this semantics, including the control broadcasts, and that they are
deadlock-free.  The MSC condition specifies only which complete executions
are admitted.  To establish deadlock-freedom, we extend the Zipper argument
of~\cite{BolligFN2026} to show that every admissible finite execution prefix
has a finite complete extension.  The parallel construct is implemented in the open-source
\ZG{} prototype, available at \url{https://zippergen.io}.

\paragraph{Related work.}
\label{sec:related}

Several constructions for MSCs and High-level MSCs
(HMSCs)~\cite{itu-msc,AlurY99,AlurEY05,GenestMSZ06} address how scenarios
can express concurrency or be combined.  MSC co-regions relax event order
on a single lifeline, whereas causal MSCs use a causal-independence
relation~\cite{GazagnaireGHTY09}.  At the level of whole scenarios,
Katoen and Lambert~\cite{KatoenL98} give a pomset semantics for the MSC'96
parallel operator.  Products of MSC languages~\cite{DarondeauGH08}
interleave events processwise and synchronize shared local events, while
scenario merging~\cite{KleinCH05,HelouetHC06} combines partial scenarios
by identifying common events.

When a global partial-order description is implemented by communicating
processes, parallel composition also raises questions of realizability.
Tuosto and Guanciale~\cite{TuostoG18} project parallel choreographies to
local products, using pomset and hypergraph semantics and requiring
disjoint input labels across parallel components.  Guanciale and
Tuosto~\cite{GuancialeT19} study pomset realizability with concurrent local
behaviour and multiset buffers.  For FIFO communication,
Kapus-Kolar~\cite{KapusKolar20} gives realizability conditions whose
parallel-composition rule requires disjoint action sets, while branching
pomsets~\cite{EdixhovenJPC24} use well-channelledness to constrain the
order of events sharing FIFO channels.  These conditions make communication
separation and ordering explicit in the global description.  In our
construction, projection assigns separate channels to parallel branches
to prevent messages from different branches from being matched.

Global-to-local projection is also central to multiparty session
types~\cite{HondaYC16,DenielouY12}, with more general projection mechanisms
and compositional specifications studied
in~\cite{MajumdarMSZ21,GheriY23}.  Concurrency can be expressed at the
level of global types: Castagna et al.~\cite{CastagnaDP12} interpret
unconstrained composition by shuffle, while Castellani et
al.~\cite{CastellaniDG23,CastellaniDG24} give event-structure semantics,
including for asynchronous communication.  At the local level, Jongmans
and Yoshida~\cite{JongmansY20} support interleaving and prove projection
correct up to weak bisimulation, using a synchronous core with asynchrony
encoded by buffer roles.  Progress in the presence of local interleaving
also motivates restrictions on dependency cycles in message-passing and
session-type systems~\cite{Kobayashi06,CoppoDYP16,JacobsBK22,JacobsBK22a}.
Lange, Tuosto, and Yoshida~\cite{LangeTY15} reconstruct graphical
choreographies from compatible asynchronous FIFO communicating machines.
Their projection uses parallel automata for participants shared by
threads, so shared participants and local concurrency with FIFO
communication are already supported in that setting.  Their starting
point is a family of communicating machines, whereas our construction
starts from a structured workflow.

Choreographic programming connects projection with the generation of
executable local code~\cite{CarboneM13,Montesi13,ShenKK23,HirschG22}.
Jongmans~\cite{Jongmans25} uses continuation-passing communications to
perform projection at run time, supporting systems whose number of
participants is determined dynamically and establishing communication
deadlock-freedom.
Asynchronous choreographic models already allow independent communications
to be reordered.  Compositional choreographies~\cite{MontesiY13} add an
explicit parallel operator for independently developed choreographies.  Grouped
communications~\cite{CruzFilipeMP18} also admit concurrent local
implementations, with correctness and deadlock-freedom guarantees in a
synchronous model, although their groups contain communications rather
than full workflows.  Projection may require additional coordination:
choreography amendment~\cite{LaneseMZ13} inserts hidden communications to
enforce projection conditions and can reduce concurrency.  Dynamic
choreographies~\cite{DallaPredaGGLM17} combine such generated control
traffic with shared roles and local parallel composition, and prefix
operations with interaction indices to prevent interference under
synchronous communication.

Generated identifiers also separate concurrent interactions in
Ozone~\cite{PlyukhinPM24} and Parkour~\cite{ShenVCLK26}.
Ozone uses integrity keys to prevent message confusion during out-of-order
local execution and proves projection correspondence and deadlock-freedom
for unordered communication.  Parkour combines explicit parallel
composition and shared participants with generated session identifiers
and control broadcasts for conditionals.  Our results concern the
combination of shared lifelines, asynchronous FIFO communication,
generated control broadcasts, and branch-local channels in a structured
workflow language.  For this combination, the projection and the global
semantics describe the same MSCs, including control broadcasts, and the
extended Zipper argument establishes completion of finite execution prefixes.

\paragraph{Outline.}
In Section~\ref{sec:preliminaries}, we recall the sequential \ZG{} language.
Section~\ref{sec:parallel} introduces the \kpar{} construct with its
syntax and semantics.
Section~\ref{sec:projection} gives the extended projection and the local
semantics of the projected interleaving operator at shared lifelines.
Section~\ref{sec:correctness} proves deadlock-freedom and
semantic correctness.
We conclude in Section~\ref{sec:conclusion}.

\section{Preliminaries: \ZG{} without Parallel}
\label{sec:preliminaries}

We recall the \ZG{} syntax and semantics from~\cite{BolligFN2026}.
A global program describes the coordination of a fixed set of lifelines
via messages, local actions, conditionals, and loops.
Projection derives a local program for each lifeline, and the Zipper
lemma establishes that the distributed execution of these local programs
is deadlock-free and matches the global semantics.
Section~\ref{sec:parallel} extends this framework with the parallel construct.

\subsection{Global programs}

Let $\mathbb{A}$ be a finite set of participant \emph{lifelines},
$\mathbb{X}$ a set of typed variables,
$\mathbb{K}$ a set of typed payload constants,
$\mathbb{F}$ a set of function names, and
$\mathbb{C}$ a set of Boolean conditions over $\mathbb{X}$.
A lifeline identifies one participant with its own local state and a
linearly ordered sequence of events.  The participant may be a software
agent, a service, or a human user.  Sharing a lifeline means sharing this
participant, whose events from different branches are interleaved.

\begin{definition}[Global programs]
\label{def:global-programs}
The set of \emph{global programs} is given by:
\[
\begin{array}{@{}r@{\ }c@{\ }l@{}}
P & ::= & \varepsilon
  \mid \mathtt{msg}\ A(\vec{x}) \to B(\vec{y})
  \mid \ActF{A}{\vec{y}}{f(\vec{x})}
  \mid P_1 \,;\, P_2 \\[3pt]
  & \mid & \mathtt{if}\ \varphi@A\ \mathtt{then}\ P_{\mathsf{then}}\ \mathtt{else}\ P_{\mathsf{else}} \\[3pt]
  & \mid & \mathtt{while}\ \varphi@A\ \mathtt{do}\ P_{\mathsf{body}}\ \mathtt{exit}\ P_{\mathsf{exit}}
\end{array}
\]
where $A,B\in\mathbb{A}$ are distinct, $f\in\mathbb{F}$, and
$\varphi\in\mathbb{C}$.
\end{definition}

In message statements ($\mathtt{msg}$), $\vec{x}$ and $\vec{y}$ range over tuples of
constants and variables.
In action statements ($\mathtt{act}$), the input tuple $\vec{x}$ may contain constants
and variables, while $\vec{y}$ is a tuple of variables used as assignment
targets.  In both kinds of statement, the variables occurring in
$\vec{y}$ are pairwise distinct.
The statement $\mathtt{msg}\ A(\vec{x})\to B(\vec{y})$ sends the values
of $\vec{x}$ from $A$ to $B$, where they are received into $\vec{y}$.
The statement $\ActF{A}{\vec{y}}{f(\vec{x})}$ performs the local
operation $f$ at lifeline $A$ and stores its results in $\vec{y}$.
Lifeline $A$ in $\mathtt{if}\ \varphi@A$ and $\mathtt{while}\ \varphi@A$ is the
\emph{owner} (decider) of the construct.
We refer to $P_{\mathsf{then}}$ and $P_{\mathsf{else}}$ as the
\emph{arms} of the conditional.

\begin{definition}[Lifelines of a program]
\label{def:lifelines}
The set $\LS{P}$ of lifelines of $P$ is defined inductively as follows:
$\LS{\varepsilon}=\emptyset$,
$\LS{\mathtt{msg}\ A(\vec{x})\to B(\vec{y})}=\{A,B\}$,
$\LS{\ActF{A}{\vec{y}}{f(\vec{x})}}=\{A\}$,
and $\LS{P_1;P_2}=\LS{P_1}\cup\LS{P_2}$.  For control constructs, we define:
\begin{align*}
\LS{\mathtt{if}\ \varphi@A\ \mathtt{then}\ P_{\mathsf{then}}\ \mathtt{else}\ P_{\mathsf{else}}}
 &= \{A\}\cup\LS{P_{\mathsf{then}}}\cup\LS{P_{\mathsf{else}}},\\
\LS{\mathtt{while}\ \varphi@A\ \mathtt{do}\ P_{\mathsf{body}}\ \mathtt{exit}\ P_{\mathsf{exit}}}
 &= \{A\}\cup\LS{P_{\mathsf{body}}}\cup\LS{P_{\mathsf{exit}}}.
\end{align*}
\end{definition}

\subsection{MSC semantics}

Let $\CName$ be a set of \emph{channel names} with a distinguished
element $\cmain$ (the top-level name; concrete channel names for
parallel regions are defined in Section~\ref{sec:channelnames}).
For lifeline $A\in\mathbb{A}$, the (infinite) \emph{local alphabet} $\Sigma_A$
contains:
\begin{itemize}
\item send letters $\mathtt{send}\ A(\vec{x})\to B[c]$ and receive
      letters $\mathtt{recv}\ A(\vec{y})\leftarrow B[c]$, for
      $B\in\mathbb{A}\setminus\{A\}$, $c\in\CName$, and payload
      tuples $\vec{x},\vec{y}$ of constants and variables;
\item local action letters $\ActF{A}{\vec{y}}{f(\vec{x})}$, where
      $f\in\mathbb{F}$, $\vec{x}$ ranges over tuples of constants and
      variables, and $\vec{y}$ over tuples of variables;
\item choice letters $\IfT{\varphi}{A},\IfF{\varphi}{A},
      \WhT{\varphi}{A},\WhF{\varphi}{A}$, for each condition
      $\varphi\in\mathbb{C}$.
\end{itemize}
In receive and local-action letters, the variables occurring in the target
tuple $\vec{y}$ are pairwise distinct.

\begin{definition}[Payload matching]
\label{def:payload-matching}
Write $\tau(x)$ for the type of
$x\in\mathbb{X}\cup\mathbb{K}$.
For $\vec{x}=(x_1,\ldots,x_m)$ and $\vec{y}=(y_1,\ldots,y_n)$, set
\[
\mathsf{match}(\vec{x},\vec{y})\ \Longleftrightarrow\
 m=n\ \land\ \bigwedge_{j=1}^{n}
 \bigl((y_j\in\mathbb{K}\land x_j=y_j)
 \lor(y_j\in\mathbb{X}\land\tau(x_j)=\tau(y_j))\bigr).
\]
Thus a receiver constant requires the same sender constant, whereas a
receiver variable accepts a component of its type.
\end{definition}

As in~\cite{BolligFN2026}, control tags have a dedicated type unavailable
to source-level variables and constants.  Let
$\mathbb{T}_{\mathsf{ctrl}}\subseteq\mathbb{K}$
be the set of these tags.  Given a source program, fix
an injective map $Q\mapsto\CtrlTag{Q}$ from its conditional and loop
subprograms into $\mathbb{T}_{\mathsf{ctrl}}$.  Syntactically equal constructs
share a tag, which is reused on every execution.  Nested control constructs
are syntactically different and therefore have distinct tags.
Under Definition~\ref{def:payload-matching}, a user receive can neither
accept the control-tag type through a variable nor provide a reserved tag
as a constant.  Thus user and control payloads cannot match each other.
Projected programs use control broadcasts to communicate conditional and loop
decisions to the other lifelines.  These broadcasts are modeled as
ordinary send/receive letters in the projected MSC semantics.  The owner
of a control construct $P$ of the form $\mathtt{if}\ \varphi@A$ or
$\mathtt{while}\ \varphi@A$ emits
$\mathtt{send}\ A(b,\CtrlTag{P})\to C[c]$
to each recipient~$C$, where $b\in\{\top,\bot\}$ is the truth value
of the guard and $\CtrlTag{P}$ is the tag assigned to~$P$.
Recipient $C$ contributes a matching
$\mathtt{recv}\ C(b,\CtrlTag{P})\leftarrow A[c]$
and branches on~$b$.
Projection inserts these messages, which obey the same FIFO rules as
user messages.  As in the proofs of~\cite{BolligFN2026}, we retain them in
enriched MSCs and erase them when forming the final observation.

As in \cite{BolligFN2026}, all results below are stated for
\emph{well-typed} programs.  In particular, every message
subprogram $\mathtt{msg}\ A(\vec{x}) \to B(\vec{y})$ satisfies $\mathsf{match}(\vec{x},\vec{y})$, every action
invocation $f(\vec{x})$ is locally type-correct for its output
tuple~$\vec{y}$, and every guard $\varphi@A$ is a Boolean expression over
values available at lifeline~$A$.

A word $w_A\in\Sigma_A^*$ is a finite sequence of event labels at
lifeline $A$, in execution order.  Its letters record symbolic actions
and communications, rather than concrete variable valuations.  An MSC
combines one such word per lifeline with FIFO message matching.

\begin{definition}[FIFO relation]
\label{def:fifo}
For a tuple $M=(w_A)_{A\in\mathbb{A}}$ with $w_A\in\Sigma_A^*$, let
$|w_A|$ be the length of $w_A$ and $w_A[j]$ its $j$th symbol, using
indices starting at~$1$.  The event set of $M$ is
\[
  E_M \df \{(A,j)\mid A\in\mathbb{A},\ 1\le j\le |w_A|\}.
\]
For $A\neq B$ and $c\in\CName$, let
$\mathsf{snd}_{A\to B[c]}(M)=(s_1,\ldots,s_m)$ be the send events
$(A,j)$ whose letter is of the form
$\mathtt{send}\ A(\cdot)\to B[c]$, listed in local order.  Let
$\mathsf{rcv}_{B\leftarrow A[c]}(M)=(r_1,\ldots,r_n)$ be the matching
sequence on the receiver side, namely the events $(B,j)$ whose letter is of the
form $\mathtt{recv}\ B(\cdot)\leftarrow A[c]$.
The \emph{local order} is
$<_M^{\mathsf{loc}}\df\{((A,j),(A,k))\in E_M^2\mid j<k\}$.
The \emph{FIFO relation} ${\lhd_M}\subseteq E_M\times E_M$ contains
the pairs $(s_k,r_k)$ for all $k\le \min(m,n)$, for all
$A\neq B$ and $c\in\CName$.
\end{definition}

\begin{definition}[MSC]
\label{def:msc}
A tuple $M=(w_A)_{A\in\mathbb{A}}$ is an \emph{MSC} if the following hold:
\begin{enumerate}
\item every receive event is matched in $\lhd_M$;
\item whenever a send event with payload $\vec{x}$ is matched to a
      receive event with payload $\vec{y}$, we have
      $\mathsf{match}(\vec{x},\vec{y})$;
\item the transitive closure of
      $\lhd_M\cup <_M^{\mathsf{loc}}$
      is a strict partial order, that is, acyclic.
\end{enumerate}
It is a \emph{complete MSC} if additionally every send event is
matched in $\lhd_M$.  Thus an MSC may have unmatched sends, representing
messages in transit.
\end{definition}

\begin{definition}[Control erasure]
\label{def:erasure}
For a tuple of local words $M=(w_A)_A$, the tuple
$\mathsf{erase}_{\mathsf{ctrl}}(M)$ is obtained by removing every
control-broadcast send or receive symbol, that is, every send/receive
letter carrying some reserved tag $\CtrlTag{Q}$, from each $w_A$.
\end{definition}

Control erasure keeps choice letters and channel names.  We extend it
pointwise to sets of MSCs.

\begin{lemma}[Control erasure preserves complete MSCs]
\label{lem:erasure}
Let $M$ be a complete MSC over the user and reserved control alphabets
specified above.  Then $\mathsf{erase}_{\mathsf{ctrl}}(M)$ is a complete MSC.
\end{lemma}
\begin{proof}
The control/user separation ensures that a matched pair is either a control
pair or a user pair.  Erasure deletes exactly the control pairs.
On each directed channel, deleting the same FIFO indices at both
endpoints preserves the matching and payload compatibility of the
remaining pairs.  Each new local-order edge abbreviates a path in the
old local order, so a cycle after erasure would give a cycle before
erasure.  This is the channel-parametric version of the erasure argument
in~\cite{BolligFN2026}.
\end{proof}

Programs without the parallel operator use only channel name $\cmain$, reducing to
one queue per directed pair as in~\cite{BolligFN2026}.
Next, we set up the channel-parametric semantics needed by parallel
branches.

For tuples of local words $M_1=(u_A)_A$ and $M_2=(v_A)_A$, define their
componentwise concatenation by
$M_1\circ M_2\df(u_Av_A)_{A\in\mathbb{A}}$.  As in~\cite{BolligFN2026},
concatenation is stable when the left factor is complete: if $M_1$ is a
complete MSC and $M_2$ is an MSC, then $M_1\circ M_2$ is an MSC; if
$M_2$ is complete as well, then $M_1\circ M_2$ is complete.  Conversely,
if $M$ is a complete MSC and $M \circ N$ is an MSC, then $N$ is an MSC
(and complete when $M \circ N$ is complete).

Let $\mathbf{0}\df(\varepsilon)_{A\in\mathbb{A}}$ denote the empty MSC
tuple.
For a letter $\alpha\in\Sigma_A$, write
$\mathsf{one}_A(\alpha)$ for the tuple with word $\alpha$ at $A$
and empty words elsewhere.  For a source message
$\mathtt{msg}\ A(\vec{x})\to B(\vec{y})$ and channel name $\ch$,
write $\mathsf{msg}^{\ch}_{A,B}(\vec{x},\vec{y})$ for the complete
MSC with local words
$\mathtt{send}\ A(\vec{x})\to B[\ch]$ at $A$ and
$\mathtt{recv}\ B(\vec{y})\leftarrow A[\ch]$ at $B$,
and $\varepsilon$ elsewhere.

For a control construct $P$ with owner $A$, the \emph{recipient set} $\Rec{P}$ is given by:
\begin{align*}
  \Rec{\mathtt{if}\ \varphi@A\ \mathtt{then}\ P_{\mathsf{then}}\ \mathtt{else}\ P_{\mathsf{else}}}
    &= (\LS{P_{\mathsf{then}}}\cup\LS{P_{\mathsf{else}}})\setminus\{A\},\\
  \Rec{\mathtt{while}\ \varphi@A\ \mathtt{do}\ P_{\mathsf{body}}\ \mathtt{exit}\ P_{\mathsf{exit}}}
    &= (\LS{P_{\mathsf{body}}}\cup\LS{P_{\mathsf{exit}}})\setminus\{A\}.
\end{align*}

Fix once and for all a global order on the lifelines.  Each finite
recipient set is enumerated by restricting this order.  Let $Q$ be
a control construct with owner $A$, and let $b\in\{\top,\bot\}$.
Recall that, for an if-construct the owner choice letter is
$\IfT{\varphi}{A}$ or $\IfF{\varphi}{A}$, and for a while-construct it
is $\WhT{\varphi}{A}$ or $\WhF{\varphi}{A}$.
The \emph{decision block} $\mathsf{Dec}_{Q}^{\ch}(b)$ is the tuple of local
words that contains, on $A$, the owner choice letter for truth value $b$
followed by the control sends
$\mathtt{send}\ A(b,\CtrlTag{Q})\to C[\ch]$ for all
$C\in\Rec{Q}$ in the fixed order.  On each recipient $C$, it contains
the matching receive
$\mathtt{recv}\ C(b,\CtrlTag{Q})\leftarrow A[\ch]$. All other local
words are empty. 
Each decision block is a complete MSC, and erasing controls leaves only
the owner choice letter.

The internal enriched semantics retains the ordinary source steps together
with the control broadcasts inserted by projection.

\begin{definition}[Internal enriched semantics]
\label{def:internal-enriched-semantics}
For a global program $P$ and channel name $\ch\in\CName$, the
\emph{internal enriched semantics} $\Enr^{\ch}(P)$ is defined as follows.
We set
\begin{align*}
\Enr^{\ch}(\varepsilon)
  &= \{\mathbf{0}\},\\
\Enr^{\ch}(\ActF{A}{\vec{y}}{f(\vec{x})})
  &= \{\mathsf{one}_A(\ActF{A}{\vec{y}}{f(\vec{x})})\},\\
\Enr^{\ch}(\mathtt{msg}\ A(\vec{x})\to B(\vec{y}))
  &= \{\mathsf{msg}^{\ch}_{A,B}(\vec{x},\vec{y})\},\\
\Enr^{\ch}(P_1;P_2)
  &= \{M_1\circ M_2\mid M_1\in\Enr^{\ch}(P_1),\
                         M_2\in\Enr^{\ch}(P_2)\},\\
\Enr^{\ch}(I)
  &= \{\mathsf{Dec}_{I}^{\ch}(\top)\circ M
        \mid M\in\Enr^{\ch}(P_{\mathsf{then}})\}\\
  &\quad{}\cup
     \{\mathsf{Dec}_{I}^{\ch}(\bot)\circ M
        \mid M\in\Enr^{\ch}(P_{\mathsf{else}})\}.
\end{align*}
Here $I=\mathtt{if}\ \varphi@A\ \mathtt{then}\ P_{\mathsf{then}}\
\mathtt{else}\ P_{\mathsf{else}}$.
For $W=\mathtt{while}\ \varphi@A\ \mathtt{do}\ P_{\mathsf{body}}\
\mathtt{exit}\ P_{\mathsf{exit}}$, let $E^{\mathsf{while}}_0$ contain the
executions
\[\mathsf{Dec}_{W}^{\ch}(\bot)\circ M_{\mathsf{exit}}\]
with $M_{\mathsf{exit}}\in\Enr^{\ch}(P_{\mathsf{exit}})$, and let
$E^{\mathsf{while}}_{k+1}$ contain the executions
\[\mathsf{Dec}_{W}^{\ch}(\top)\circ M_{\mathsf{body}}\circ M\]
with $M_{\mathsf{body}}\in\Enr^{\ch}(P_{\mathsf{body}})$ and
$M\in E^{\mathsf{while}}_k$.
Then $\Enr^{\ch}(W)=\bigcup_{k\ge 0}E^{\mathsf{while}}_k$.
The observation obtained by erasing control messages is
$\sem{P}^{\ch}\df\mathsf{erase}_{\mathsf{ctrl}}(\Enr^{\ch}(P))$.
\end{definition}

The rule for the parallel operator is added in
Definition~\ref{def:semantics-parallel}.  We write
$\sem{P}_{\mathsf{src}}$ for $\sem{P}^{\cmain}$, the source-level
observation used in the correctness theorem.  Despite the subscript, this
observation still carries the compiler-assigned branch channel names, which
distinguish FIFO queues in the MSC representation.

Section~\ref{sec:semantics} explains why admissibility must be checked
before the control broadcasts are erased.

\subsection{Projection and local programs}

For a fixed lifeline $A$, the projection $\proj{A}{P}$ derives a
\emph{local program} for $A$.
The grammar of local programs for $A$ is given as follows:
\[
\begin{array}{@{}r@{\ }c@{\ }l@{}}
S & ::= & \varepsilon
  \mid \mathtt{send}\ A(\vec{x})\to B[c]
  \mid \mathtt{recv}\ A(\vec{y})\leftarrow B[c]
  \mid \ActF{A}{\vec{y}}{f(\vec{x})}
  \mid S_1 \,;\, S_2 \\[3pt]
  & \mid & \mathtt{if}\ \varphi@A\ \mathtt{then}\ S_{\mathsf{then}}\ \mathtt{else}\ S_{\mathsf{else}}
  \mid \mathtt{if}\ A(\vec{y})\leftarrow B[c]\ \mathtt{then}\ S_{\mathsf{then}}\ \mathtt{else}\ S_{\mathsf{else}} \\[3pt]
  & \mid & \mathtt{while}\ \varphi@A\ \mathtt{do}\ S_{\mathsf{body}}\ \mathtt{exit}\ S_{\mathsf{exit}}
  \mid \mathtt{while}\ A(\vec{y})\leftarrow B[c]\ \mathtt{do}\ S_{\mathsf{body}}\ \mathtt{exit}\ S_{\mathsf{exit}}
\end{array}
\]
In each target tuple $\vec{y}$, the variables are pairwise distinct.
The local constructs $\mathtt{if}\ \varphi@A$ and
$\mathtt{while}\ \varphi@A$ are used at the lifeline that evaluates the
guard and records the corresponding choice letter; this is the meaning
of the subscript $\mathsf{own}$ below.
Recipient-side constructs $\mathtt{if}\ A(\vec{y})\leftarrow B[c]$
and $\mathtt{while}\ A(\vec{y})\leftarrow B[c]$ use a non-empty tuple
$\vec{y}$ of constants and variables.
Writing $\vec{y}=(y_1,y_2,\ldots)$, the first component $y_1$ is a
Boolean variable for the truth value (later, projected control receives use
the second component to carry the construct tag).
Moreover, $c\in\CName$: the projection rules below determine the channel
name used at each send and receive.

\begin{definition}[Local trace semantics]
\label{def:local-trace-semantics}
For a local program $S$ at lifeline $A$, the complete local trace
language $\ltr{A}{S}\subseteq\Sigma_A^*$ is defined inductively.  For
\begin{align*}
I_{\mathsf{own}} &= \mathtt{if}\ \varphi@A\ \mathtt{then}\ S_{\mathsf{then}}\
       \mathtt{else}\ S_{\mathsf{else}},\\
I_{\mathsf{recv}} &= \mathtt{if}\ A(\vec{y})\leftarrow B[\ch]\ \mathtt{then}\
       S_{\mathsf{then}}\ \mathtt{else}\ S_{\mathsf{else}},\\
W_{\mathsf{own}} &= \mathtt{while}\ \varphi@A\ \mathtt{do}\ S_{\mathsf{body}}\
       \mathtt{exit}\ S_{\mathsf{exit}},\\
W_{\mathsf{recv}} &= \mathtt{while}\ A(\vec{y})\leftarrow B[\ch]\ \mathtt{do}\
       S_{\mathsf{body}}\ \mathtt{exit}\ S_{\mathsf{exit}},
\end{align*}
the semantics is given as follows:
\begin{align*}
\ltr{A}{\varepsilon}
  &= \{\varepsilon\},\\
\ltr{A}{\mathtt{send}\ A(\vec{x})\to B[\ch]}
  &= \{\mathtt{send}\ A(\vec{x})\to B[\ch]\},\\
\ltr{A}{\mathtt{recv}\ A(\vec{y})\leftarrow B[\ch]}
  &= \{\mathtt{recv}\ A(\vec{y})\leftarrow B[\ch]\},\\
\ltr{A}{\ActF{A}{\vec{y}}{f(\vec{x})}}
  &= \{\ActF{A}{\vec{y}}{f(\vec{x})}\},\\
\ltr{A}{S_1;S_2}
  &= \{uv\mid u\in\ltr{A}{S_1},\ v\in\ltr{A}{S_2}\},\\
\ltr{A}{I_{\mathsf{own}}}
  &= \{\IfT{\varphi}{A}u\mid u\in\ltr{A}{S_{\mathsf{then}}}\}
     \cup
     \{\IfF{\varphi}{A}u\mid u\in\ltr{A}{S_{\mathsf{else}}}\}.
\end{align*}
For a receive-guarded conditional with owner $B$, we write
$\vec{y}_{\top}$ and $\vec{y}_{\bot}$ for the received payload tuples
with first component $\top$ or $\bot$ and all other components unchanged,
respectively.  With this, we define
\[
\begin{aligned}
\ltr{A}{I_{\mathsf{recv}}}
  &= \{\mathtt{recv}\ A(\vec{y}_{\top})\leftarrow B[\ch]\,u
        \mid u\in\ltr{A}{S_{\mathsf{then}}}\}\\
  &\quad{}\cup
     \{\mathtt{recv}\ A(\vec{y}_{\bot})\leftarrow B[\ch]\,u
        \mid u\in\ltr{A}{S_{\mathsf{else}}}\}.
\end{aligned}
\]
At the owner's lifeline, a complete loop trace consists of finitely many
iterations followed by the exit.  Let $T_0$ contain the
words $\WhF{\varphi}{A}v$ with $v\in\ltr{A}{S_{\mathsf{exit}}}$, and let
$T_{k+1}$ contain the words $\WhT{\varphi}{A}uw$ with
$u\in\ltr{A}{S_{\mathsf{body}}}$ and $w\in T_k$.
Then $\ltr{A}{W_{\mathsf{own}}}=\bigcup_{k\ge 0}T_k$.

For the receive-guarded loop, let
$r_b=\mathtt{recv}\ A(\vec{y}_b)\leftarrow B[\ch]$ for
$b\in\{\top,\bot\}$, define $R_0=\{r_{\bot}v\mid
v\in\ltr{A}{S_{\mathsf{exit}}}\}$ and $R_{k+1}=\{r_{\top}uw\mid
u\in\ltr{A}{S_{\mathsf{body}}},\ w\in R_k\}$, and set
$\ltr{A}{W_{\mathsf{recv}}}=\bigcup_{k\ge 0}R_k$.
We write
$\lpref{A}{S} \df \{u\mid \exists v.\; uv\in\ltr{A}{S}\}$
for the prefix closure of $\ltr{A}{S}$.  Hence
$\ltr{A}{S}\subseteq\lpref{A}{S}$, and $\varepsilon\in\lpref{A}{S}$
whenever $\ltr{A}{S}$ is nonempty.
\end{definition}

The local trace language generates candidate words for one lifeline.
It does not by itself impose communication well-formedness: a send
letter in one local word need not have a matching receive until the
tuple of local words is checked by the MSC conditions in the
distributed semantics below.

\section{Parallel Regions}
\label{sec:parallel}

We extend global programs with parallel regions whose branches may share
lifelines.  Projection assigns branch-local channel names to keep their
communications separate.

\subsection{Syntax}
\label{sec:syntax-parallel}

\begin{definition}[Extended global programs]
\label{def:extended-global}
The grammar of Definition~\ref{def:global-programs} is extended with:
\[
  P \ ::=\ \ldots \;\mid\; \kpar(P_1,\ldots,P_n) \qquad (n\geq 2)
\]
Each $P_i$ is a \emph{branch} and is itself a full global program
(in particular, branches may contain $\mathtt{if}$, $\mathtt{while}$,
and nested $\kpar$).
The lifelines of a parallel region are
$\LS{\kpar(P_1,\ldots,P_n)} = \LS{P_1}\cup\ldots\cup\LS{P_n}$.
\end{definition}

The extended typing rule is componentwise:
$\kpar(P_1,\ldots,P_n)$ is well-typed if and only if every $P_i$ is
well-typed under the same variable types and lifeline environments.
The existing message, action, and control constructs retain their syntax
and typing rules.  The parallel construct adds no requirement of disjoint
lifelines or disjoint writes.
If a lifeline occurs in several branches, projection will combine the corresponding local branch programs by the local interleaving operator introduced in Section~\ref{sec:projection}.

\subsection{Example: two mailboxes}
\label{sec:mailboxes-example}

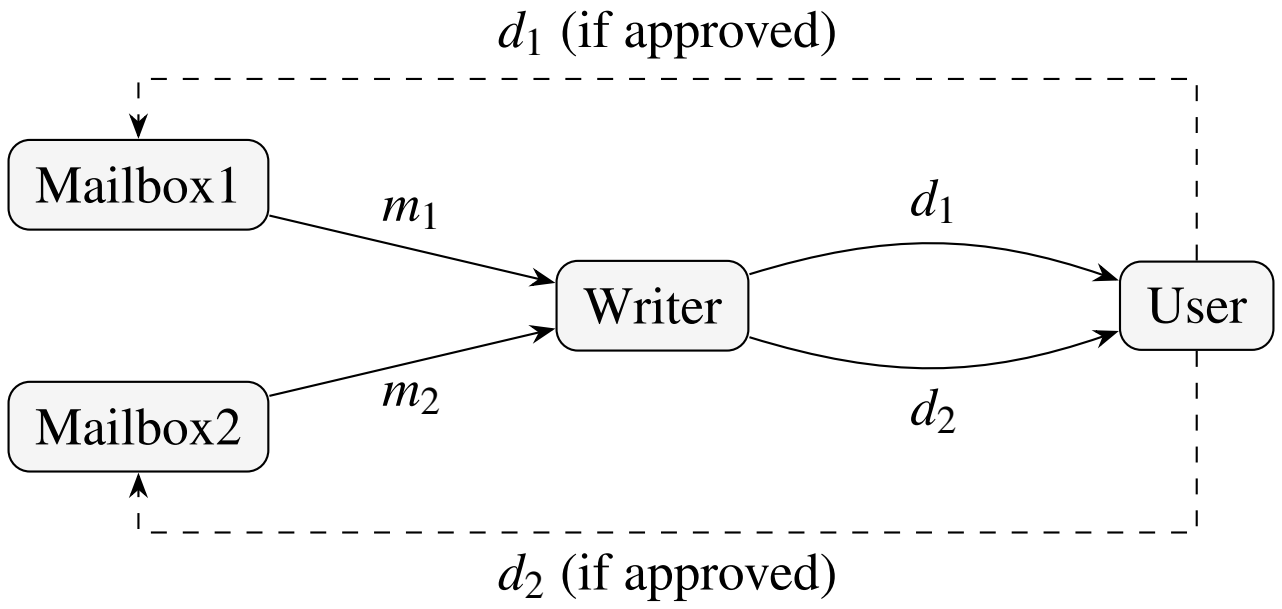
\begin{figure}[!ht]
\centering
\begin{tikzpicture}[>=Stealth, every node/.style={font=\small},
  participant/.style={draw,rounded corners,fill=gray!8,inner sep=5pt}]
\node[participant] (m1) at (0,0.8) {Mailbox1};
\node[participant] (m2) at (0,-0.8) {Mailbox2};
\node[participant] (w) at (3.4,0) {Writer};
\node[participant] (u) at (7,0) {User};
\draw[->] (m1) -- node[above] {$m_1$} (w);
\draw[->] (m2) -- node[below] {$m_2$} (w);
\draw[->] (w) to[bend left=18] node[above] {$d_1$} (u);
\draw[->] (w) to[bend right=18] node[below] {$d_2$} (u);
\draw[->,dashed] (u.north) -- (7,1.5)
  -- node[above] {$d_1$ (if approved)} (0,1.5) -- (m1.north);
\draw[->,dashed] (u.south) -- (7,-1.5)
  -- node[below] {$d_2$ (if approved)} (0,-1.5) -- (m2.south);
\end{tikzpicture}
\caption{Source-level messages in Program~\ref{lst:mailboxes}.  Dashed
arrows are taken only when the corresponding draft is approved.}
\label{fig:mailboxes}
\end{figure}

Consider a user's work and personal mailboxes, represented by Mailbox1
and Mailbox2.  Program~\ref{lst:mailboxes} processes one email from each
mailbox, using the same Writer to draft replies and the same User to
approve them.  Each branch retrieves an email and asks Writer for a draft,
which Writer sends to User.  If User approves, the reply is sent through the
corresponding mailbox.  The two branches use distinct variables at the
shared lifelines so that each retains its own email, draft, and decision.
Figure~\ref{fig:mailboxes} shows the message routes.

\begin{lstlisting}[float=!ht,caption={Two email workflows sharing Writer and User.},label={lst:mailboxes}]
parallel(
    act Mailbox1 : m1 = next() ;
    msg Mailbox1(m1) -> Writer(m1) ;
    act Writer : d1 = draft(m1) ;
    msg Writer(d1) -> User(d1) ;
    act User : a1 = approve(d1) ;
    if a1@User then
        msg User(d1) -> Mailbox1(r1) ;
        act Mailbox1 : status1 = send_reply(r1)
    else
        skip,

    act Mailbox2 : m2 = next() ;
    msg Mailbox2(m2) -> Writer(m2) ;
    act Writer : d2 = draft(m2) ;
    msg Writer(d2) -> User(d2) ;
    act User : a2 = approve(d2) ;
    if a2@User then
        msg User(d2) -> Mailbox2(r2) ;
        act Mailbox2 : status2 = send_reply(r2)
    else
        skip
)
\end{lstlisting}

The outer block composes the two workflows in parallel, and \texttt{skip}
denotes the empty program $\varepsilon$.  Writer and User can therefore
interleave their work on the two emails instead of processing them in a
fixed order.

The distinct variables in this example simplify the application logic.
In general, the parallel construct also permits shared writes, which it
treats as ordinary interleaved local actions.  If the final value of a
local variable matters, the programmer must ensure that the updates are
independent, commutative, or intentionally ordered by messages.

\begin{samepage}
Projection at Writer yields
$\parloc(S_1,S_2)$, with branch-local channel names
$c_i=\cmain.o.i$, where $o$ labels the outer parallel region
(Definition~\ref{def:channelnames}).  For $i=1,2$, we have
\[
\begin{aligned}
S_i ={}& \mathtt{recv}\ \mathsf{Writer}(m_i)
          \leftarrow \mathsf{Mailbox}_i[c_i]\,;\\
       & \mathtt{act}\ \mathsf{Writer}:d_i=\mathsf{draft}(m_i)\,;\\
       & \mathtt{send}\ \mathsf{Writer}(d_i)\to\mathsf{User}[c_i].
\end{aligned}
\]
The local interleaving operator $\parloc$, defined in
Section~\ref{sec:projection}, preserves the receive--draft--send order
within each component.  Separate channels ensure that each draft reaches
the receive of its own branch, even when Writer sends the drafts in one
order and User receives them in the other.
\end{samepage}

The approval conditionals also illustrate the role of control messages.
Projection sends User's decision to the corresponding mailbox on $c_i$,
so that the mailbox knows whether to await an approved draft or finish.
These generated messages are included when checking MSC validity.
In this example, every shuffle of complete enriched branch executions
is an MSC.  Section~\ref{sec:semantics} gives an example where the MSC
filter excludes a cyclic shuffle.

\subsection{Channel Names}
\label{sec:channelnames}

Send/receive actions in different branches of the same \kpar{} region
may use the same source-level channel $A\to B$.  The compiler therefore
refines each directed FIFO channel $A\to B$ by an internal channel name
$c\in\CName$, yielding subchannels $(A,B,c)$.  FIFO order is maintained
per subchannel.

For example, let $P_i=\mathtt{msg}\ A(x_i)\to B(y_i)$ for $i=1,2$.
In $P_1;P_2$, both lifelines execute the first message before the second.
In $\kpar(P_1,P_2)$, generated branch-local channels allow send order
$1,2$ at $A$ and receive order $2,1$ at $B$.
Each receive still matches its own branch's send.  One shared FIFO queue
would instead match the first send to the first receive, confusing the branches.

\begin{definition}[Channel names]
\label{def:channelnames}
Each \kpar{} occurrence in a program carries a distinct \emph{occurrence
label} $o$.  $\CName$ is the set of finite paths whose
steps are pairs $o.i$ of an occurrence label $o$ and a positive branch index
$i$.  The root path is $\cmain$, and if $\ch\in\CName$ then $\ch.o.i$ appends
the pair $(o,i)$ to the path $\ch$.
Top-level sends and receives in branch $i$ of a \kpar{} occurrence $o$
reached under current channel $\ch$ carry $\ch.o.i$.
\end{definition}

Occurrence labels can be represented by positions in the program syntax
tree (the prototype uses node identity), while indices identify branches
within a node.  A nested \kpar{} extends the path further: for example,
$\cmain.o_1.2.o_2.1$ denotes branch~1 of occurrence $o_2$ nested in
branch~2 of occurrence $o_1$.  Distinct syntactic branch occurrences are
assigned distinct channel names.
The compiler draws channel names from $\CName$, using a finite subset
for each program and only $\cmain$ when the program contains no parallel
region.

For a program $P$ reached under current channel $\ch$, let
$\Chc{\ch}{P}$ be the finite set of branch-local channel names generated by
parallel constructs in $P$, including $P$ itself if it is parallel:
\[
\begin{aligned}
\Chc{\ch}{\varepsilon}
  &= \Chc{\ch}{\mathtt{msg}\ A(\vec{x})\to B(\vec{y})}
   = \Chc{\ch}{\ActF{A}{\vec{y}}{f(\vec{x})}}
   = \emptyset,\\
\Chc{\ch}{P_1;P_2}
  &= \Chc{\ch}{P_1}\cup\Chc{\ch}{P_2},\\
\Chc{\ch}{\mathtt{if}\ \varphi@A\ \mathtt{then}\ P_{\mathsf{then}}\ \mathtt{else}\ P_{\mathsf{else}}}
  &= \Chc{\ch}{P_{\mathsf{then}}}\cup\Chc{\ch}{P_{\mathsf{else}}},\\
\Chc{\ch}{\mathtt{while}\ \varphi@A\ \mathtt{do}\ P_{\mathsf{body}}\ \mathtt{exit}\ P_{\mathsf{exit}}}
  &= \Chc{\ch}{P_{\mathsf{body}}}\cup\Chc{\ch}{P_{\mathsf{exit}}},\\
\Chc{\ch}{\kpar^{o}(P_1,\ldots,P_n)}
  &= \bigcup_{i=1}^n
     \bigl(\{\ch.o.i\}\cup\Chc{\ch.o.i}{P_i}\bigr).
\end{aligned}
\]
Every element of $\Chc{\ch}{P}$ strictly extends $\ch$, so
$\ch\notin\Chc{\ch}{P}$. In particular, $\ch.o.i\notin\Chc{\ch.o.i}{P_i}$.
Distinct occurrence labels give two separation properties.  For a fixed
occurrence $o$, the sets $C_{o,i}=\{\ch.o.i\}\cup\Chc{\ch.o.i}{P_i}$
for its branches $i=1,\ldots,n$ are pairwise disjoint, since they extend
the distinct prefixes $\ch.o.i$.  Moreover, every generated channel name
other than $\cmain$ has a unique originating branch occurrence, identified
by its final step $o.i$.  Since FIFO matching requires equal channel names,
a matched send and receive belong to the same originating branch occurrence.
We refer to these properties as \emph{channel-origin uniqueness}.
Each set $C_{o,i}$ includes the channels generated by nested parallel
regions.  Consequently, a nested branch's channel set is contained in that
of its enclosing branch.

Control broadcasts inherit the current channel: a control construct $Q$
in branch~$i$ of occurrence $o$ reached under $\ch$ sends its tagged
messages on $\ch.o.i$.  Nested parallel branches extend this path again.
The channel separates branch queues, while $\CtrlTag{Q}$ identifies the
control construct.

\subsection{Semantics}
\label{sec:semantics}

The internal enriched semantics of a parallel region consists of the
complete MSCs that arise as shuffles of one enriched execution from each
branch, evaluated under the branch-local channel names assigned in
Section~\ref{sec:channelnames}.  The source observation is obtained by
applying control erasure to this enriched semantics, as in
Definition~\ref{def:internal-enriched-semantics}.

\begin{definition}[Shuffle]
\label{def:shuffle}
Let $M=(w_A)_{A\in\mathbb{A}}$ and
$M_i=(u^i_A)_{A\in\mathbb{A}}$ for $1\le i\le n$ be tuples of local
words.  We say that $M$ is a \emph{shuffle} of $M_1,\ldots,M_n$
if, for each $A\in\mathbb{A}$, the word $w_A$ is an interleaving of
$u^1_A,\ldots,u^n_A$, that is, there exist order-preserving injections
$\phi_i : \{1,\ldots,|u^i_A|\} \to \{1,\ldots,|w_A|\}$
with pairwise disjoint ranges that together cover
$\{1,\ldots,|w_A|\}$, such that
$w_A[\phi_i(k)] = u^i_A[k]$ for all $i,k$.
\end{definition}

\begin{definition}[Internal semantics of \kpar]
\label{def:semantics-parallel}
Let $P=\kpar^{o}(P_1,\ldots,P_n)$ with occurrence label $o$.  Its internal
enriched semantics under current channel $\ch$ is
\[
\begin{aligned}
\Enr^{\ch}(P)
  = \bigl\{\,M \;\bigm|\;&
    M \text{ is a shuffle of some }
    M_1\in\Enr^{\ch.o.1}(P_1),\ldots,
   M_n\in\Enr^{\ch.o.n}(P_n)
    \text{ and } \\&M \text{ is a complete MSC}
  \,\bigr\}.
\end{aligned}
\]
\end{definition}

Together with Definition~\ref{def:internal-enriched-semantics}, this defines
the internal enriched semantics of all extended programs.  The
control-erased observation remains
$\sem{P}^{\ch}=\mathsf{erase}_{\mathsf{ctrl}}(\Enr^{\ch}(P))$.

The shuffle relation describes all branch-local interleavings, and the
MSC condition (the \emph{MSC filter}) selects the admissible complete tuples.
Since branch channel sets are pairwise disjoint, every shuffle of complete
branch MSCs preserves FIFO payload matching and matches every send and receive.
The filter therefore excludes exactly the shuffles with a causal cycle.
Consider again the two branches $A\to B$ and $B\to A$ from the
introduction.  If each lifeline places its receive before its send,
the message edges and local orders form a causal cycle, so the MSC
condition excludes this shuffle.

Generated control broadcasts can also contribute to a causal cycle.  Erasing
these broadcasts before applying the MSC filter would accept tuples that
cannot arise as projected executions.  Consider the following program
(where payloads are omitted):
\[
  P=\kpar^{o}(I,\mathtt{msg}\ B\to A)
  \qquad\text{where}\qquad
  I=\mathtt{if}\ \varphi@A\ \mathtt{then}\ \ActF{B}{y}{f()}
       \ \mathtt{else}\ \ActF{B}{y}{g()} .
\]
Projection emits a control message from $A$ to $B$ in either arm.  In
the execution in which the guard is true, the message carries the value
$\top$.  A local shuffle may put, on $A$, the receive of the $B\to A$
message before the owner choice and its control send, and, on $B$, the
control receive and selected action before the $B\to A$ send.  After
control erasure, the tuple has no causal cycle:
it contains the $B\to A$ message together with local choice/action
order.  Before erasure, however, using the branch-local channels $\cmain.o.1$
and $\cmain.o.2$ from Section~\ref{sec:channelnames}, the control edge
creates the cycle
\[
\begin{aligned}
\mathtt{send}\ B\to A[\cmain.o.2]
  &~~\longrightarrow~~ \mathtt{recv}\ A\leftarrow B[\cmain.o.2]\\
  &~~\longrightarrow~~ \mathtt{send}\ A(\top,\CtrlTag{I})\to B[\cmain.o.1]\\
  &~~\longrightarrow~~ \mathtt{recv}\ B(\top,\CtrlTag{I})\leftarrow A[\cmain.o.1]\\
  &~~\longrightarrow~~ \mathtt{send}\ B\to A[\cmain.o.2],
\end{aligned}
\]
where arrows abbreviate message edges or local-order paths.  Thus the
tuple is not a distributed execution.  This is why parallel composition
filters enriched tuples first and erases control broadcasts only
afterwards.

If every $\Enr^{\ch.o.i}(P_i)$ is nonempty, choose one MSC from each
and concatenate them in branch order $1,\ldots,n$.  This is a shuffle
of the branch MSCs.  It is complete by stability of concatenation with
a complete left factor, and hence belongs to $\Enr^{\ch}(P)$.
Thus the filter preserves nonemptiness.

\section{Projection and Local Semantics}
\label{sec:projection}

To project a \kpar{} region, we extend the local program grammar with a
local interleaving operator:
\[
  S \ ::=\ \ldots \;\mid\; \parloc(S_1,\ldots,S_n)
\]
where $\parloc(S_1,\ldots,S_n)$ interleaves the branch-local programs while
preserving the internal order of each component.
Send and receive operations carry the generated channel names, which the
runtime uses to select the corresponding queues.  Nested parallel regions
within a component generate further names as in Section~\ref{sec:channelnames}.

The projection carries the current channel $\ch$ as a
superscript, written $\projch{A}{P}{\ch}$ (recall that
$\ch\notin\Chc{\ch}{P}$ according to Section~\ref{sec:channelnames}).
The top-level call uses $\ch=\cmain$.

Using the global lifeline order fixed above, for a control construct $Q$
with owner $B$ and truth value $b\in\{\top,\bot\}$, let
$\mathsf{bcast}_{B,Q}^{\ch}(b)$ denote the local program
\[
  \mathtt{send}\ B(b,\CtrlTag{Q})\to C_1[\ch]\,;\;\ldots\;;\,
  \mathtt{send}\ B(b,\CtrlTag{Q})\to C_m[\ch],
\]
where $\Rec{Q}=\{C_1,\ldots,C_m\}$ in that order.  If
$\Rec{Q}=\emptyset$, this sequence is $\varepsilon$.

\begin{definition}[Full projection]
\label{def:projection-parallel}
The projection $\projch{A}{P}{\ch}$ is defined by structural induction on $P$
as follows:
\begin{align*}
\projch{A}{\varepsilon}{\ch} &= \varepsilon, \\
\projch{A}{\ActF{A}{\vec{y}}{f(\vec{x})}}{\ch}
  &= \ActF{A}{\vec{y}}{f(\vec{x})}, \\
\projch{A}{\ActF{B}{\vec{y}}{f(\vec{x})}}{\ch} &= \varepsilon
  \quad (A\neq B), \\
\projch{A}{\mathtt{msg}\ A(\vec{x})\to B(\vec{y})}{\ch}
  &= \mathtt{send}\ A(\vec{x})\to B[\ch], \\
\projch{A}{\mathtt{msg}\ B(\vec{x})\to A(\vec{y})}{\ch}
  &= \mathtt{recv}\ A(\vec{y})\leftarrow B[\ch]
  \quad (A\neq B), \\
\projch{A}{\mathtt{msg}\ B(\vec{x})\to C(\vec{y})}{\ch}
  &= \varepsilon
  \quad (A\notin\{B,C\}), \\
\projch{A}{P_1;P_2}{\ch}
  &= \projch{A}{P_1}{\ch};\projch{A}{P_2}{\ch}
\end{align*}
For
\[
  I = \mathtt{if}\ \varphi@B\
      \mathtt{then}\ P_{\mathsf{then}}\
      \mathtt{else}\ P_{\mathsf{else}},
\]
control broadcasts use channel name $\ch$:
\[
\projch{A}{I}{\ch}
\;=\;
\begin{cases}
  \mathtt{if}\ \varphi@A\ \mathtt{then}\
      \mathsf{bcast}_{A,I}^{\ch}(\top)\,;\,\projch{A}{P_{\mathsf{then}}}{\ch}\
    \mathtt{else}\
      \mathsf{bcast}_{A,I}^{\ch}(\bot)\,;\,\projch{A}{P_{\mathsf{else}}}{\ch}
    & \text{if } A=B, \\[4pt]
  \mathtt{if}\ A(z,\CtrlTag{I})\leftarrow B[\ch]\ \mathtt{then}\ \projch{A}{P_{\mathsf{then}}}{\ch}\
    \mathtt{else}\ \projch{A}{P_{\mathsf{else}}}{\ch}
    & \text{if } A\in\Rec{I}, \\[4pt]
  \varepsilon & \text{otherwise.}
\end{cases}
\]
For
\[
  W = \mathtt{while}\ \varphi@B\
      \mathtt{do}\ P_{\mathsf{body}}\
      \mathtt{exit}\ P_{\mathsf{exit}},
\]
we set
\[
\projch{A}{W}{\ch}
\;=\;
\begin{cases}
  \mathtt{while}\ \varphi@A\ \mathtt{do}\
      \mathsf{bcast}_{A,W}^{\ch}(\top)\,;\,\projch{A}{P_{\mathsf{body}}}{\ch}\
    \mathtt{exit}\
      \mathsf{bcast}_{A,W}^{\ch}(\bot)\,;\,\projch{A}{P_{\mathsf{exit}}}{\ch}
    & \text{if } A=B, \\[4pt]
  \mathtt{while}\ A(z,\CtrlTag{W})\leftarrow B[\ch]\ \mathtt{do}\
      \projch{A}{P_{\mathsf{body}}}{\ch}\
    \mathtt{exit}\ \projch{A}{P_{\mathsf{exit}}}{\ch}
    & \text{if } A\in\Rec{W}, \\[4pt]
  \varepsilon & \text{otherwise.}
\end{cases}
\]
In the recipient cases, $z$ is a fresh Boolean variable.
For $P=\kpar^{o}(P_1,\ldots,P_n)$ with occurrence label $o$,
set $\ch_i = \ch.o.i$ and $S_A^i=\projch{A}{P_i}{\ch_i}$:
\[
\projch{A}{P}{\ch}
\;=\;
  \parloc(S_A^1,\ldots,S_A^n).
\]
\end{definition}

The local semantics of \parloc{} interleaves the traces of its components.
To retain the component of each letter in the correctness proof, we attach
tags to the letters and erase them when forming ordinary traces.

\begin{definition}[\parloc{} local trace semantics]
\label{def:parloc-semantics}
The tagged complete local trace language $\ltr{A}{S}^{\dagger}$ is defined
as in Definition~\ref{def:local-trace-semantics}: atomic programs add no
tags, and the rules for sequential composition, conditionals, and loops
are applied recursively.  A \emph{tagged interleaving} of words
$w_1^{\dagger},\ldots,w_n^{\dagger}$ is an ordinary shuffle in which
each letter $\alpha^{\dagger}$ from component $j$ is replaced by
$\langle j,\alpha^{\dagger}\rangle$.  We define
\[
\begin{aligned}
  &\ltr{A}{\parloc(S_1,\ldots,S_n)}^{\dagger}\\
  &\quad =
  \bigl\{\,v^{\dagger} \;\bigm|\;
    \exists\,w_1^{\dagger}\in\ltr{A}{S_1}^{\dagger},\ldots,
    w_n^{\dagger}\in\ltr{A}{S_n}^{\dagger}\colon
    v^{\dagger}\text{ is a tagged interleaving of }
    w_1^{\dagger},\ldots,w_n^{\dagger}
  \,\bigr\}.
\end{aligned}
\]
Restriction to outer component~$j$ selects letters with outer mark $j$
and removes that mark.  The forget map recursively removes all marks:
$\forget(\alpha)=\alpha$ and
$\forget(\langle j,\alpha^{\dagger}\rangle)=\forget(\alpha^{\dagger})$,
extended letterwise to words.
We set
\[
  \ltr{A}{S}\df\forget(\ltr{A}{S}^{\dagger})
  \qquad\text{and}\qquad
  \lpref{A}{S}\df\forget(\lpref{A}{S}^{\dagger}),
\]
where $\lpref{A}{S}^{\dagger}$ is the prefix closure of
$\ltr{A}{S}^{\dagger}$.
\end{definition}

For example, suppose $S_1$ and $S_2$ contain no \parloc{} operator and
have local traces $\alpha\beta$ and $\gamma$, respectively.
Then $\langle 1,\alpha\rangle\langle 2,\gamma\rangle\langle 1,\beta\rangle$
is a tagged trace of $\parloc(S_1,S_2)$, and $\forget$ maps it to
$\alpha\gamma\beta$.
An outer \parloc{} operator places its component tag around any tags
already attached by inner operators.  For example,
$\langle 2,\langle 1,\alpha\rangle\rangle$ records component~2 of the
outer operator and component~1 of its inner operator.

The three naming mechanisms have different roles: channel names select
communication queues, control tags identify conditional and loop
constructs, and component tags record which component contributed each
letter.  Component tags are used only in the proof.

\begin{definition}[Distributed program and semantics]
\label{def:distributed-semantics}
A \emph{distributed program} $\mathcal{D}=(S_A)_{A\in\mathbb{A}}$
assigns one local program from the extended grammar to each lifeline.
Its \emph{complete semantics} and \emph{prefix semantics} are,
respectively:
\begin{align*}
\sem{\mathcal{D}}
  &\;\df\;
  \Bigl\{(w_A)_A \;\Bigm|\;
    w_A\in\ltr{A}{S_A}\text{ for all }A,\
    (w_A)_A\text{ is a complete MSC}\Bigr\},\\[4pt]
\sempref{\mathcal{D}}
  &\;\df\;
  \Bigl\{(w_A)_A \;\Bigm|\;
    w_A\in\lpref{A}{S_A}\text{ for all }A,\
    (w_A)_A\text{ is an MSC}\Bigr\}.
\end{align*}
\end{definition}

Note that we have $\sem{\mathcal{D}}\subseteq\sempref{\mathcal{D}}$.

For a well-typed extended program $P$ and a current channel $\ch$, write
$D_P^{\ch}\df\bigl(\projch{A}{P}{\ch}\bigr)_{A\in\mathbb{A}}$.
The top-level projected distributed program is $D_P\df D_P^{\cmain}$.
The semantic objects are related as follows:
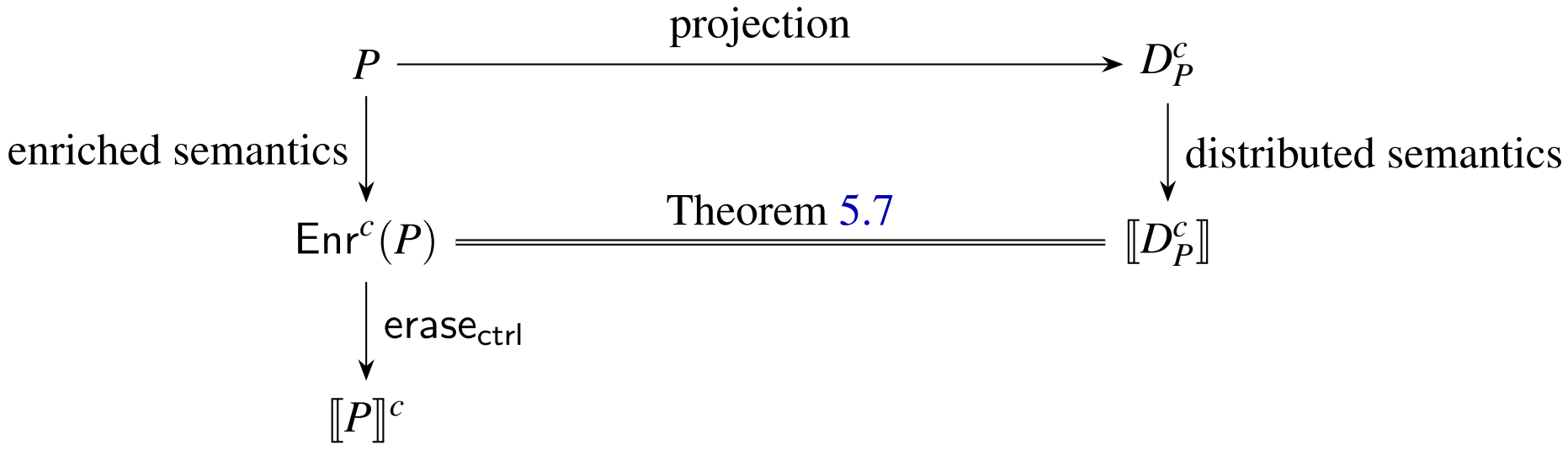
\begin{center}
\begin{tikzpicture}[>=Stealth, every node/.style={font=\small}]
\node (p) at (0,1.4) {$P$};
\node (d) at (6.3,1.4) {$D_P^{\ch}$};
\node (e) at (0,0) {$\Enr^{\ch}(P)$};
\node (s) at (6.3,0) {$\sem{D_P^{\ch}}$};
\node (o) at (0,-1.4) {$\sem{P}^{\ch}$};
\draw[->] (p) -- node[above]{projection} (d);
\draw[->] (p) -- node[left]{enriched semantics} (e);
\draw[->] (d) -- node[right]{distributed semantics} (s);
\draw[double] (e) -- node[above]{Theorem~\ref{thm:correctness}} (s);
\draw[->] (e) -- node[right]{$\mathsf{erase}_{\mathsf{ctrl}}$} (o);
\end{tikzpicture}
\end{center}
Thus $\Enr^{\ch}(P)$ and $\sem{D_P^{\ch}}$ retain control messages,
$\sem{P}^{\ch}$ erases them, and
$\sem{P}_{\mathsf{src}}=\sem{P}^{\cmain}$ fixes the initial channel.
All four retain the compiler-assigned branch channel names.

\paragraph{Scheduler and implementation.}
The open-source Python prototype of \ZG{} implements parallel regions
with one sequential executor per lifeline.  Branches share its local state.
The scheduler
interleaves their actions without concurrent access by multiple threads.
When the executor reaches $\parloc(S_1,\ldots,S_n)$, it stores one
residual program per component and uses a round-robin policy: starting
from the component after the one chosen last, it examines the residuals in
order.
A send, a local action, and a choice step are always enabled
and executed immediately.
A receive is enabled only when the corresponding subchannel already
contains a message.  If it does not, the scheduler skips to the next component.
Thus a blocked receive in one branch does not force the whole shared
lifeline to wait.
The executor leaves the \parloc{} node once every component has finished
its local program.

Operational runs are acyclic because receives require available messages,
so the executor need not test MSC validity in advance.  The theorems below
describe the abstract MSC semantics, while the round-robin executor selects
particular interleavings from it.

\section{Correctness}
\label{sec:correctness}

We extend deadlock-freedom and semantic correctness from~\cite{BolligFN2026}
to parallel regions.

The main step is the Zipper lemma (Lemma~\ref{lem:zipper-extended}), which
extends local execution prefixes to complete MSCs while preserving any
continuation that has already begun.  In its parallel case, component tags
allow us to recover the branch prefixes, complete them by induction, and
combine the results without changing the existing interleaving.  This
construction uses prefix-freeness of complete tagged traces
(Lemma~\ref{lem:local-prefix-free}) and inequalities relating the numbers
of sends and receives on each channel (Lemma~\ref{lem:fifo-count}).  We
derive these inequalities from the Zipper postcondition.  The proof of the
first inequality adapts the argument for an auxiliary consequence
in~\cite{BolligFN2026}.  The sequential and
control cases adapt the decomposition arguments of~\cite{BolligFN2026} to
tagged traces.  The Zipper lemma then gives deadlock-freedom by taking empty
continuations and provides the sequential factorization used in the
correctness proof.

For ordinary or tagged words, $u$ is called a \emph{prefix} of $v$, written
$u\preceq v$, if $uw=v$ for some word $w$.
A language is \emph{prefix-free} if none of its words is a proper
prefix of another.  We extend this prefix order componentwise to tuples:
$(u_A)_A\preceq(v_A)_A$ if $u_A\preceq v_A$ for every $A$.
In particular, MSC prefixes are componentwise prefixes of their local words.

\begin{definition}[Zipper postcondition]
\label{def:zip-post}
Let $P$ be a well-typed extended program, and fix a channel name
$\ch$.
For each lifeline $A$, write
$S_A=\projch{A}{P}{\ch}$ for its projection.
For tuples of local words
$U=(u_A)_A$, $\bar{U}=(\bar{u}_A)_A$, and $V=(v_A)_A$, we write
\[
  \ZipPost_{P}^{\ch}(U,\bar{U},V)
\]
if the following hold:
\begin{enumerate}
\item for every $A$: $u_A\preceq\bar{u}_A$,\quad
      $\bar{u}_A\in\ltr{A}{S_A}$,\quad and
      $(v_A\neq\varepsilon\;\Longrightarrow\;\bar{u}_A=u_A)$;
\item $\bar{U}$ is a complete MSC;
\item $(u_A v_A)_A$ is an MSC;
\item $(\bar{u}_A v_A)_A$ is an MSC.
\end{enumerate}
\end{definition}

This is exactly the Zipper postcondition of~\cite{BolligFN2026},
except that projections are parameterized by a current channel name $\ch$.
In particular, condition~2 requires $\bar U$ to be a complete MSC of the
\emph{projected} words.  These still contain the control broadcasts that
projection emits for the $\mathtt{if}$ and $\mathtt{while}$ constructs of
$P$; the corresponding source-level MSC is recovered only by erasing them,
which is done for the final observable statement.
The core constructs retain the current channel $\ch$.  At a parallel
region with occurrence label $o$, branch $i$ uses $\ch.o.i$, which is
distinct from the channel names generated by parallel regions within $P_i$.

Ordinary shuffle need not preserve prefix-freeness.  As a language-level
example, $L_1=\{a,ba\}$ and $L_2=\{b,ab\}$ are prefix-free, but their
shuffle contains both $ab$ and its proper extension $abab$.
Component tags distinguish the origins of these letters.  The proof uses
the following property of tagged traces.

\begin{lemma}[Prefix-freeness of complete local traces]
\label{lem:local-prefix-free}
For every local program $S$ and lifeline $A$,
$\ltr{A}{S}^{\dagger}$ is prefix-free.
\end{lemma}

\begin{proof}
By structural induction on $S$.  Atomic programs and $\varepsilon$ are
immediate.  Sequential composition uses the induction hypotheses for
the two factors.  For conditionals and loops, two complete traces with one a
prefix of the other agree on their first control letter, hence select the same
arm or take the same first step (a further iteration versus the loop exit), and
the claim follows by the induction hypothesis on the chosen subprogram.  For
$\parloc(S_1,\ldots,S_n)$, suppose two complete tagged traces are comparable by
prefix.  As the component tags are explicit, restricting both to each component
yields complete traces of the corresponding $S_j$. If the prefix were strict, some
component trace would be a strict prefix of another complete component trace,
contradicting the induction hypothesis.  For local programs without \parloc{}, this is
ordinary prefix-freeness of $\ltr{A}{S}$.
\end{proof}

Recall the channel-origin uniqueness property of
Section~\ref{sec:channelnames}: communication events on
$C_{o,i}=\{\ch.o.i\}\cup\Chc{\ch.o.i}{P_i}$ belong to branch~$i$
of occurrence~$o$, and FIFO matching stays on the same channel.

Channel-origin uniqueness separates syntactic branch occurrences.
Repeated executions of the same occurrence, for example inside a loop,
reuse their channel names.  To handle matching across a prefix/continuation
boundary, we compare the numbers of sends and receives with those in a
complete Zipper witness.
For a directed channel $A\to B[d]$, write $\sndcnt{A}{B}{d}(w)$ and
$\rcvcnt{A}{B}{d}(w)$ for its numbers of sends and receives in $w$.

\begin{lemma}[FIFO counts from a Zipper completion]
\label{lem:fifo-count}
Suppose $U,\bar U,V$ satisfy conditions~1--3 of
Definition~\ref{def:zip-post}.  For every directed channel $A\to B[d]$:
\begin{enumerate}
\item $\rcvcnt{A}{B}{d}(u_B)\le\sndcnt{A}{B}{d}(u_A)$.
      In particular, $U$ is an MSC.
\item If $\bar u_B=u_B$, then
      $\sndcnt{A}{B}{d}(u_A)\le\rcvcnt{A}{B}{d}(u_B)$.
\end{enumerate}
\end{lemma}
\begin{proof}
For~(1), if the inequality failed, completeness of $\bar U$ would give
\[
\sndcnt{A}{B}{d}(\bar u_A)
 =\rcvcnt{A}{B}{d}(\bar u_B)
 \ge\rcvcnt{A}{B}{d}(u_B)
 >\sndcnt{A}{B}{d}(u_A).
\]
Thus $\bar u_A\neq u_A$, so condition~1 forces $v_A=\varepsilon$.
Then $(u_Xv_X)_X$ has an unmatched receive, contrary to condition~3.
Every receive in $U$ therefore keeps its FIFO match from $(u_Xv_X)_X$.
Payload matching and acyclicity follow by restriction, so $U$ is an MSC.
For~(2), prefix inclusion and completeness give
\[
\sndcnt{A}{B}{d}(u_A)
 \le\sndcnt{A}{B}{d}(\bar u_A)
 =\rcvcnt{A}{B}{d}(\bar u_B)
 =\rcvcnt{A}{B}{d}(u_B).\qedhere
\]
\end{proof}

Part~(1) is the channel-parametric argument for the auxiliary consequence
``$U$ is an MSC'' of $\ZipPost$ in~\cite{BolligFN2026}.
Part~(2) uses equality with the chosen completion, not just completeness
of an untagged local trace.  In the decorated construction below, a
complete tagged prefix equals its tagged completion by
Lemma~\ref{lem:local-prefix-free}, which provides this equality.
Note that the lemma uses no structural induction and does not assume condition~4.

The proof below uses two elementary properties of the
decorated trace semantics of a \parloc{} node.  \emph{Restriction:} a tagged
prefix restricts componentwise to tagged prefixes of the components, and a
tagged complete trace restricts to tagged complete component traces.
\emph{Assembly:} conversely, interleaving complete tagged traces of the
components yields a complete tagged trace of the \parloc{} node whose
componentwise restrictions are those traces
(Definition~\ref{def:parloc-semantics}).  Component tags are proof witnesses
and do not add runtime events; channel names, not tags, determine FIFO
matching for send and receive letters.

\begin{lemma}[Zipper Lemma]
\label{lem:zipper-extended}
Let $P$ be a well-typed extended program, and fix a channel name
$\ch$.
For each lifeline $A$, let $S_A=\projch{A}{P}{\ch}$.
Let $U=(u_A)_A$ and $V=(v_A)_A$ be tuples of local words such that:
\begin{itemize}
\item for every $A$: $u_A\in\lpref{A}{S_A}$;
\item for every $A$: $v_A\neq\varepsilon\;\Longrightarrow\;
      u_A\in\ltr{A}{S_A}$
      (if $A$ has started the continuation, it has finished $P$);
\item $(u_Av_A)_A$ is an MSC.
\end{itemize}
Then there exists $\bar{U}$ such that $\ZipPost_{P}^{\ch}(U,\bar{U},V)$.
\end{lemma}

\begin{proof}
We prove, by induction on $P$, a decorated strengthening of the lemma.  For each
lifeline $A$, fix a tagged lift
$u_A^{\dagger}\in\lpref{A}{S_A}^{\dagger}$ with
$\forget(u_A^{\dagger})=u_A$, chosen complete whenever
$v_A\neq\varepsilon$.  This is possible because then $u_A$ is complete, and
complete untagged traces are $\forget$-images of complete tagged traces.  The
strengthened claim is that, for every such choice of lifts, there exist tagged completions
$\bar u_A^{\dagger}\in\ltr{A}{S_A}^{\dagger}$ such that
\[
  u_A^{\dagger}\preceq\bar u_A^{\dagger}
  \qquad\text{and}\qquad
  v_A\neq\varepsilon ~\Longrightarrow~
  \bar u_A^{\dagger}=u_A^{\dagger},
\]
and such that, writing
$\bar U=(\forget(\bar u_A^{\dagger}))_A$, conditions~2--4 of
Definition~\ref{def:zip-post} hold.  Since tags affect neither FIFO matching
nor the MSC relation, this strengthened claim implies the stated lemma.

\emph{Inherited cases.}
The atomic cases follow~\cite{BolligFN2026}.  For $P=Q_1;Q_2$, factor
each fixed lift as $u_A^{\dagger}=a_A^{\dagger}b_A^{\dagger}$ at the
sequential boundary.  Tagged prefix-freeness gives the same side conditions
as in the core proof: $b_A^{\dagger}\neq\varepsilon$ or
$v_A\neq\varepsilon$ implies that $a_A^{\dagger}$ is complete, and
$v_A\neq\varepsilon$ implies that $b_A^{\dagger}$ is complete.
Apply the decorated induction hypothesis to $Q_1$ with continuation
$\forget(b_A^{\dagger})v_A$, strip its complete MSC, and apply it to
$Q_2$ with continuation $v_A$.  Concatenating the tagged completions
extends the chosen lift: whenever $b_A^{\dagger}$ or $v_A$ is nonempty,
the first application keeps $a_A^{\dagger}$ fixed.  If $v_A$ is nonempty,
both factors stay fixed.  FIFO and MSC checks take place after forgetting tags.

For conditionals and loops, decision-prefix stripping removes the initial
control prefix and leaves all tags on the remaining events intact.
If a local prefix ends inside the decision block, its remainder is empty
and it has no continuation.  Recursive completions preserve the tagged
remainders and are prefixed by the completed decision block.
For a loop owned by $B$, follow the secondary induction in the core Zipper proof:
count unfoldings of the current loop occurrence in the parsed owner prefix
$u_B^{\dagger}$.  Tagged prefix-freeness fixes the body boundaries, including
when nested loops share the owner and guard.  The count excludes $V$ and
decreases after stripping the first decision block and body prefix.
It counts parsed unfoldings, not occurrences of the guard label.
All these cases carry the current channel $\ch$ unchanged.

\emph{Parallel case.}
Let $P=\kpar^{o}(P_1,\ldots,P_n)$, with
$S_A=\parloc(S_A^1,\ldots,S_A^n)$ and $S_A^i=\projch{A}{P_i}{\ch.o.i}$.

\emph{Channel discipline.}
For this fixed occurrence $o$, write
$C_i=C_{o,i}=\{\ch.o.i\}\cup\Chc{\ch.o.i}{P_i}$ for the channels of
branch $i$.  The sets $C_1,\ldots,C_n$ are pairwise disjoint,
so a send or receive on a channel in $C_i$ belongs to branch $i$, and its FIFO
matching event, if any, lies on a channel in $C_i$.

\emph{Branch prefixes.}
Restricting $u_A^{\dagger}$ to letters whose outer tag is $i$ and removing that tag
gives $u_A^{i,\dagger}\in\lpref{A}{S_A^i}^{\dagger}$, complete whenever
$u_A^{\dagger}$ is; put $u_A^i=\forget(u_A^{i,\dagger})$ and $U^i=(u_A^i)_A$
(by the channel discipline, a communication letter has outer tag $i$
exactly when its channel lies in $C_i$).
Let $v_X^i$ be the subword of $v_X$ consisting of communications on $C_i$.
Then $(u_X^iv_X^i)_X$ is an MSC: it retains all communications on these
channels, hence their FIFO matches, and deleting other events preserves
payload matching and acyclicity.  If $v_X^i\neq\varepsilon$, then
$v_X\neq\varepsilon$, so the chosen $u_X^{\dagger}$ and its restriction
$u_X^{i,\dagger}$ are complete.  The decorated induction hypothesis for
$P_i$ therefore applies to these prefixes and continuations.  It yields
completions $\bar u_A^{i,\dagger}=u_A^{i,\dagger}\delta_A^i$ and a witness
$\ZipPost_{P_i}^{\ch.o.i}(U^i,\bar U^i,V^i)$ after forgetting tags.
Lemma~\ref{lem:fifo-count}(1) applied to this witness shows that $U^i$ is
an MSC.  This uses the Zipper induction hypothesis only for the proper
subprogram $P_i$.

\emph{Branch completions and assembly.}
Each $\bar U^i=(\forget(\bar u_A^{i,\dagger}))_A$ is a complete MSC.
Append the
suffixes $\delta_A^1,\ldots,\delta_A^n$ to $u_A^{\dagger}$, with outer tags
restored, forming $\bar u_A^{\dagger}$; its restriction to outer component $i$ is the complete
trace $\bar u_A^{i,\dagger}$, so by the semantics of $\parloc{}$,
$\bar u_A^{\dagger}\in\ltr{A}{S_A}^{\dagger}$.  Put
$\bar u_A=\forget(\bar u_A^{\dagger})$, so $u_A\preceq\bar u_A\in\ltr{A}{S_A}$.
If $v_A\neq\varepsilon$ then $u_A^{\dagger}$, hence each $u_A^{i,\dagger}$, is
complete; as $u_A^{i,\dagger}\preceq\bar u_A^{i,\dagger}$, prefix-freeness
(Lemma~\ref{lem:local-prefix-free}) gives $\delta_A^i=\varepsilon$, whence
$\bar u_A=u_A$.

\emph{Condition~2.}
$\bar U=(\bar u_A)_A$ is a complete MSC.  Completeness and payload matching are
inherited from the complete branch MSCs $\bar U^i$, the $C_i$ being disjoint.
For acyclicity, give the old letters level $0$ and the letters of $\delta_A^i$
level $i$.  Levels never decrease along local-order edges (old letters,
then $\delta^1,\ldots,\delta^n$).  They also never decrease along FIFO edges:
a match within level $0$ or
within one $\delta^i$ stays there, and an old send completed by a new receive
induces an edge from level $0$ to level $i$.  A $\delta^i$-send matches
neither an old receive (old receives are already matched to old sends in $U^i$)
nor a $\delta^j$-receive with $j\neq i$ (the $C_i$ are disjoint).  A cycle would
thus stay within one level. Level $0$ is acyclic as a subgraph of $(u_Av_A)_A$,
and level $i$ as a subgraph of $\bar U^i$.

\emph{Conditions~3 and~4.}
Condition~3 is the hypothesis that $(u_Av_A)_A$ is an MSC.
Conditions~1--3 are now established for $U,\bar U,V$, so
Lemma~\ref{lem:fifo-count} applies to this already constructed witness.
Take a receive in $v_B$ on $A\to B[d]$.  Since $v_B\neq\varepsilon$,
condition~1 gives $\bar u_B=u_B$.  If $v_A=\varepsilon$, part~(2) gives
$\sndcnt{A}{B}{d}(u_A)\le\rcvcnt{A}{B}{d}(u_B)$, leaving no send for
this additional receive in the MSC $(u_Xv_X)_X$, a contradiction.
Thus $v_A\neq\varepsilon$ and $\bar u_A=u_A$.  Both endpoints are
unchanged, so the receive keeps its matching send and payload.
Receives in $\bar U$ keep their matches because $\bar U$ is complete
and the continuation is appended.

For acyclicity, split events into old ($U$), completion ($\delta$),
and continuation ($V$).  No lifeline carries both a completion and a
continuation event, by condition~1.  Part~(1) ensures that every old
receive is matched to an old send.  All completion communications are
matched inside the complete MSC $\bar U$, so no FIFO edge joins
completion and continuation events.  Every cross-boundary edge therefore
runs from an old event to a completion or continuation event.
Any cycle would lie in $\bar U$ or in $(u_Av_A)_A$, both acyclic.
This proves condition~4 without using the Zipper lemma for $P$ itself.
Forgetting the tags, $\ZipPost_P^{\ch}(U,\bar U,V)$ holds.
\end{proof}

Two further consequences used in the correctness proof follow as in
\cite{BolligFN2026}.  First, $V$ is an MSC by stripping the complete
prefix $\bar U$ from the MSC $(\bar u_Av_A)_A$.
Second, if all $u_A$ are complete local traces, choose complete tagged
lifts in the decorated Zipper construction.  Tagged prefix-freeness
forces every completion to equal its prefix, so $U=\bar U$ is complete.
Thus the complete-prefix factorization needed for composition and loop
unfolding remains valid even though untagged interleavings need not be
prefix-free.

\begin{definition}[Deadlock-free]
\label{def:deadlock-free}
A distributed program $\mathcal{D}$ is \emph{deadlock-free} if for
every $M\in\sempref{\mathcal{D}}$, there exists $M'\in\sem{\mathcal{D}}$
with $M\preceq M'$.
\end{definition}

This is finite-prefix extendability: a finite completion exists for every
admissible prefix.  It does not assert that every run terminates, even if
every enabled component is eventually selected, or that external actions
terminate in the concrete application.

With parallel regions, an untagged prefix need not determine which branch
performed each action.  Theorem~\ref{thm:deadlock-freedom} therefore proves
the stronger property that every admissible tagged prefix of a projected
program admits a completion, preserving the branch history already executed.

\begin{theorem}[Deadlock-freedom]
\label{thm:deadlock-freedom}
Let $P$ be a well-typed extended \ZG{} program, possibly with nested
\kpar{} regions.  Then $D_P$ is deadlock-free.
More precisely, put $S_A=\projch{A}{P}{\cmain}$ and let
$m_A^{\dagger}\in\lpref{A}{S_A}^{\dagger}$ for every $A$.
If $(\forget(m_A^{\dagger}))_A\in\sempref{D_P}$, then there exist
$\bar m_A^{\dagger}\in\ltr{A}{S_A}^{\dagger}$ such that
$m_A^{\dagger}\preceq\bar m_A^{\dagger}$ for every $A$ and
$(\forget(\bar m_A^{\dagger}))_A\in\sem{D_P}$.
\end{theorem}

\begin{proof}
Apply the decorated strengthening proved in
Lemma~\ref{lem:zipper-extended} to the chosen tagged prefixes, with
$U=(\forget(m_A^{\dagger}))_A$ and $V=(\varepsilon)_A$.
Its hypotheses hold: $U\in\sempref{D_P}$, and the continuation condition
holds automatically because all continuations are empty.  The resulting
tagged completions extend the chosen
prefixes and erase to a complete MSC in $\sem{D_P}$, as required.
Every untagged local prefix has a tagged lift, so forgetting tags also
gives deadlock-freedom in the sense of Definition~\ref{def:deadlock-free}.
\end{proof}

\begin{theorem}[Inductive Correctness]
\label{thm:correctness}
For every well-typed extended program $P$ and channel name $\ch$,
\[
  \sem{D_P^{\ch}}=\Enr^{\ch}(P).
\]
Consequently,
$\mathsf{erase}_{\mathsf{ctrl}}(\sem{D_P})=\sem{P}_{\mathsf{src}}$.
This erasure removes the generated control broadcasts and retains channel names.
\end{theorem}

\begin{proof}
We prove the enriched equality by induction on $P$.

The cases $\varepsilon$, $\mathtt{act}$, $\mathtt{msg}$, sequential
composition, $\mathtt{if}$, and $\mathtt{while}$ follow~\cite{BolligFN2026}.
Its decomposition arguments apply at the enriched level using fixed tagged
lifts, prefix-freeness from Lemma~\ref{lem:local-prefix-free}, and the
consequences after Lemma~\ref{lem:zipper-extended}.
The current channel $\ch$ stays unchanged through decision blocks, whose
control tags $\CtrlTag{Q}$ separate broadcasts from ordinary messages.
Sequential factorization uses Lemma~\ref{lem:zipper-extended} and
cancellation of MSC concatenation.  The remaining case is
$P=\kpar^{o}(P_1,\ldots,P_n)$.

If $M\in\Enr^{\ch}(P)$, then by definition $M$ is a complete MSC shuffle
of some $M_i\in\Enr^{\ch.o.i}(P_i)$.  By induction,
$M_i\in\sem{D_{P_i}^{\ch.o.i}}$ for every $i$.  On each lifeline, the same
shuffle yields a complete trace of $\projch{A}{P}{\ch}$ by
Definition~\ref{def:parloc-semantics}.
Hence $M\in\sem{D_P^{\ch}}$.

Conversely, let $M\in\sem{D_P^{\ch}}$.  Choose complete tagged lifts
of its local words, restrict them to component~$i$, and forget tags,
obtaining $M_i$.  Channel-origin uniqueness ensures that each restriction
retains both endpoints of every communication on its branch-local channels.
Thus completeness, payload matching, and acyclicity are inherited from
$M$.  The restricted local traces are complete by
Definition~\ref{def:parloc-semantics}, so
$M_i\in\sem{D_{P_i}^{\ch.o.i}}=\Enr^{\ch.o.i}(P_i)$ by induction.
Since $M$ is a complete MSC shuffle of the $M_i$, it belongs to
$\Enr^{\ch}(P)$ by Definition~\ref{def:semantics-parallel}.

The observable equality follows by taking $\ch=\cmain$ and using
$\sem{P}_{\mathsf{src}}
=\mathsf{erase}_{\mathsf{ctrl}}(\Enr^{\cmain}(P))$.
\end{proof}

Without \kpar{}, erasing the uniform channel name $\cmain$ recovers the
statement of~\cite{BolligFN2026}.

\section{Conclusion}
\label{sec:conclusion}

We have extended \ZG{} with parallel regions whose branches are full
workflows and may share lifelines.  The projected programs generate exactly
the complete MSC shuffles of enriched branch executions, including control
broadcasts.  The extended Zipper argument gives every admissible finite
execution prefix a finite complete extension.  Future work includes
identifying static conditions under which every shuffle of complete branch
executions is an MSC.

\paragraph{Acknowledgments.}
This work was partly supported by the ``France 2030'' government investment plan
managed by ANR, under the reference ANR-23-PEIA-0006.\label{LastBodyPage}

\bibliographystyle{eptcs}
\bibliography{lit}

\end{document}